\documentclass[12pt]{spieman}  
\usepackage{amsmath,amsfonts,amssymb}
\usepackage[whole]{bxcjkjatype}
\usepackage{graphicx}
\usepackage{setspace}
\usepackage{tocloft}
\title{Ray-tracing simulations of ultra-short-focal-length Wolter-I X-ray optics for small satellites}

\author[a]{Yamato Ishida}
\author[a]{Yusuke Yoshida}
\author[a]{Makoto Yoshihara}
\author[a]{Kazuki Taguchi}
\author[a]{Ryota Funahama}
\author[a]{Yuto Nakagawa}
\author[a]{Daichi Miyahara}
\author[b]{Koki Sakuta}
\author[a]{Kazuki Ampuku}
\author[a]{Keitoku Yoshihira}
\author[a]{Yoshimi Niwa}
\author[a]{Tomoyo Ogawa}
\author[a]{Tetsuo Kano}
\author[a]{Naoki Ishida}
\author[a]{Wataru Kato}
\author[a]{Kana Ando}
\author[c]{Yoichi Yatsu}
\author[d]{Kouichi Hagino}
\author[e]{Yoshizumi Miyoshi}
\author[f]{Kazushi Asamura}
\author[b]{Hirofumi Noda}
\author[g]{Takayuki Hayashi}
\author[h]{Daiki Ishi}
\author[f]{Yoshitomo Maeda}
\author[f]{Noriko Yamasaki}
\author[d]{Toru Tamagawa}
\author[i]{Yoshitaka Inoue}
\author[j]{Takashi Okajima}
\author[j,k]{Keisuke Tamura}
\author[l]{Kikuko Miyata}
\author[m]{Gota Yamaguchi}
\author[n]{Hiroto Motoyama}
\author[o]{Akinari Ito}
\author[o]{Shutaro Mohri}
\author[p]{Takehiro Kume}
\author[p]{Yusuke Matsuzawa}
\author[p]{Yoichi Imamura}
\author[p]{Takahiro Saito}
\author[p]{Kentaro Hiraguri}
\author[p]{Hirokazu Hashizume}
\author[m,n]{Hidekazu Mimura}
\author[a]{Ikuyuki Mitsuishi}

\affil[a]{Graduate School of Science, Tokai National Higher Education and Research System, Nagoya University, Furo-cho, Chikusa-ku, Nagoya, Aichi, 464-8603, JAPAN}
\affil[b]{Astronomical Institute, Tohoku University, 6-3 Aramaki Aza-Aoba, Aoba-ku, Sendai, Miyagi, 980-8578, JAPAN}
\affil[c]{Department of Physics, Institute of Science Tokyo, 2-12-1 Ookayama, Meguro-ku, Tokyo, 152-8550, JAPAN}
\affil[d]{RIKEN, 2-1 Hirosawa, Wako, Saitama, 351-0198, JAPAN}
\affil[e]{Institute for Space-Earth Environmental Research, Nagoya University, Furo-cho, Chikusa-ku, Nagoya, Aichi, 464-8601, JAPAN}
\affil[f]{
Japan Aerospace Exploration Agency, Institute of Space and Astronautical Science, 3-1-1 Yoshinodai, Chuo-ku, Sagamihara, Kanagawa, 252-5210, JAPAN}
\affil[g]{Department of Physics, Kyoto University, Kyoto 606-8502, Japan}
\affil[h]{Chuo University, 1-13-27 Kasuga, Bunkyo-ku, Tokyo 112-8551 Japan}
\affil[i]{IMV CORPORATION, 2-6-10 Takejima, Nishiyodogawa-ku, Osaka, 555-0011, JAPAN}
\affil[j]{NASA/GSFC, 8800 Greenbelt Road, Greenbelt, MD 20771, USA}
\affil[k]{Center for Space Sciences and Technology, University of Maryland, Baltimore County (UMBC), Baltimore, MD 21250, USA}
\affil[l]{Meijo University, 1-501 Shiogamaguchi, Tempaku-ku, Nagoya, Aichi, 468-8502, JAPAN}
\affil[m]{RIKEN/SPring-8, 1-1-1 Kouto, Sayo-cho, Sayo-gun, Hyogo, 679-5198, JAPAN}
\affil[n]{Research Center for Advanced Science and Technology, The University of Tokyo, 4-6-1 Komaba, Meguro-ku, Tokyo, 153-8904, JAPAN}
\affil[o]{School of Engineering, The University of Tokyo, 7-3-1 Hongo, Bunkyo-ku, Tokyo, 113-8656, JAPAN}
\affil[p]{Natsume Optical Corporation, 3461 Kamichyaya, Kanae, Iida, Nagano, 395-0808, JAPAN}

\cftpagenumbersoff{figure}
\cftpagenumbersoff{table} 
\begin{document} 
\maketitle

\begin{abstract}
We are developing compact, high-sensitivity X-ray imaging instruments for small satellites, including CubeSats.
Using ray-tracing simulations, we evaluated nested Wolter-I X-ray optics comprising five shells with diameters of 20, 40, 60, 80, and 100 mm, a focal length of 250 mm, and a total axial length of 200 mm, assuming a satellite approximately 500 mm on a side.
The on-axis effective areas at 0.5, 1.0, and 2.0 keV were 26, 3.4, and 2.2 $\mathrm{cm^2}$, respectively, reflecting the trade-off between geometrical aperture area and the critical energy for total external reflection.
Both geometrical image broadening and stray light degrade off-axis imaging performance.
For double-bounce rays only, without figure errors, the half-power diameters (HPDs) at 0.5 keV and $10^\prime$ off-axis were approximately $70^{\prime\prime}$, $21^{\prime\prime}$, and $21^{\prime\prime}$ for the 20 mm mirror, 100 mm mirror, and nested optics, respectively.
At the same off-axis angle, the nested-optics HPD increased to $66^{\prime\prime}$ at 4.0 keV.
Shortening the 20 mm mirror from 200 to 50 mm improved the HPD including stray light from $557^{\prime\prime}$ to $78^{\prime\prime}$ at $20^\prime$ off-axis.
However, stray light can offset this improvement.
These results guide the design of ultra-short-focal-length nested X-ray optics, considering effective area, off-axis imaging performance, and stray-light contributions.
\end{abstract}


{\noindent \footnotesize\textbf{*}Ikuyuki Mitsuishi,  \linkable{mitsuisi@u.phys.nagoya-u.ac.jp} }

\section{INTRODUCTION}
\label{sec:intro}
X-ray astronomy has developed through observations using flight platforms such as balloons, sounding rockets, and satellites.
Satellites, in particular, enable much longer observations than balloons and sounding rockets and generally offer greater resources in terms of payload mass, volume, and power consumption, thereby supporting a broad range of observational studies of astronomical objects.
In recent years, high-performance X-ray astronomy satellites such as Chandra\cite{Weisskopf2002_PASP}, XMM-Newton\cite{Jansen2001_aa}, and XRISM\cite{Tashiro2025_pasj} have enabled precision observations that exploit excellent angular and energy resolution.
However, improvements in instrument performance have been accompanied by larger and more complex missions, with increasing development costs and longer development schedules becoming major challenges.
Against this background, interest has grown in space observations using small satellites, including CubeSats, which offer the prospect of relatively low-cost development over shorter timescales.

Although small satellites impose constraints on instrument mass, volume, and power consumption, they can enable observations tailored to specific scientific objectives.
In particular, distinct observing strategies, such as long-term monitoring of selected sources and studies of temporal variability, are expected to yield scientific results complementary to those of large satellites.
Scientific observations using small satellites have also been realized in X-ray astronomy in recent years.
For example, HaloSat\cite{Kaaret2019_apj} was a 6U (100mm$\times$200mm$\times$300mm) CubeSat mission designed to observe soft X-ray emission from hot gas associated with the Milky Way, whereas NinjaSat\cite{Tamagawa2025_pasj} is also a 6U CubeSat mission designed for long-duration monitoring and variability studies of bright X-ray point sources.
These achievements demonstrate that CubeSats can serve as useful observing platforms for X-ray astronomy\cite{Takeda2025_pasj,Ampuku2026_apj}.
However, HaloSat and NinjaSat employ non-imaging X-ray instruments.
Although non-imaging instruments enable X-ray observations with relatively simple configurations, they cannot readily separate different sources and background emission spatially within the field of view.
Introducing X-ray imaging optics allows spatial separation of the target and background emission and may improve sensitivity under suitable observing conditions.
Nevertheless, small satellites, particularly CubeSats, impose severe constraints on the mass and volume available for the optics.
In particular, design parameters such as total mirror length, diameter, and focal length differ substantially from those of conventional X-ray optics on large flight satellites, making direct application of existing optical designs difficult.
New X-ray optical systems suited to the limited resources of small satellites are therefore required.

In recent years, research and development based on various optical designs have advanced the miniaturization of X-ray optics, including focal lengths of a few hundred millimeters or less.
For example, a short-focal-length X-ray optics based on silicon pore optics is under development for the GEO-X microsatellite mission\cite{Ezoe2022_spieproc}, while the Einstein Probe\cite{Yuan2018_spieproc} has realized wide-field X-ray observations using lobster-eye optics.
In addition, compact Wolter-I X-ray optics for the lunar science mission concept CubeX have been investigated through ray-tracing simulations\cite{Kashyap2020_ao}, with a focus on the overall performance of nested X-ray optics consisting of 24 or 34 mirror shells.
These studies illustrate various approaches to the development of compact, short-focal-length X-ray optics.
For Wolter-I optics, which have been widely employed aboard large astronomical satellites, further systematic investigation of the optical performance of individual mirror shells is important for the design of ultra-short-focal-length X-ray optics for small satellites.
In particular, understanding the contributions of individual mirror shells to the overall effective area, off-axis imaging performance, and stray light of nested X-ray optics is essential for optimizing the optical design.

We have developed and characterized two high-angular-resolution X-ray optics, one for soft X-ray observations and the other for hard X-ray observations, for each of the fourth and fifth flights of the joint Japan--US Focusing Optics X-ray Solar Imager (FOXSI) sounding rocket program\cite{Krucker2009_SPIE,Yamaguchi2023_rsi,Ampuku2024_SPIE,Fujii2026_pasp,Mitsuishi2026_pasp}.
Building on the fabrication and characterization techniques established through the development of monolithic electroformed Ni Wolter-I mirrors, we are currently developing ultra-short-focal-length X-ray optics for small satellites while retaining the basic mirror structure\cite{Mitsuishi2026_spieproc}.
We are also pursuing COMIX (Compact Modular Imager for X-rays), a project aimed at developing high-sensitivity instruments for X-ray imaging spectroscopy aboard small flight platforms, and are investigating specific scientific missions based on these technologies.
In ultra-short-focal-length Wolter-I optics, reducing the focal length at a fixed mirror diameter increases the grazing-incidence angle, thereby decreasing reflectivity at higher energies.
Furthermore, shortening the focal length while maintaining the total mirror length increases the ratio of mirror length to focal length, necessitating detailed evaluation of geometrical image broadening and stray-light contributions under off-axis illumination.
These characteristics must therefore be evaluated systematically when designing the optics.

In this study, we used ray-tracing simulations to evaluate the performance of ultra-short-focal-length Wolter-I X-ray optics with a focal length of 250 mm, intended for small satellites.
For nested optics comprising five mirror shells with diameters of 20, 40, 60, 80, and 100 mm, we evaluated the energy and off-axis-angle dependence of effective area and imaging performance.
We further investigated the effects of figure errors, stray light, and total mirror length on optical performance.
Through these analyses, we aim to clarify the fundamental performance characteristics and design challenges of ultra-short-focal-length Wolter-I optics and provide a basis for future development of small-satellite X-ray optics and consideration of observing missions.
In this paper, we extend our earlier SPIE proceedings paper\cite{Ishida2026_spieproc} by providing a more comprehensive analysis of the optical performance and discussing the implications for the design optimization of ultra-short-focal-length Wolter-I X-ray optics.

\section{RAY-TRACE SIMULATION}
\label{sec:simulation}
This section describes the ray-tracing simulator used in this study to quantitatively evaluate the expected performance of X-ray optics and optimize design parameters according to scientific objectives.

In addition to mirrors, the simulator can reproduce components within the X-ray optical system, including light blockers, apertures, and precollimators\cite{Ampuku2024_SPIE}.
To obtain more realistic predictions of imaging performance, we also performed simulations incorporating axial figure errors of the mirrors, which are a major source of image degradation\cite{Fujii2026_pasp}.
In this simulator, changes in reflection angle due to figure errors are approximated as stochastic perturbations following a Cauchy distribution\cite{Yoshida2024_SPIE}.
These perturbations were applied independently to reflections from the paraboloid and hyperboloid.
For the distribution scale parameter $\gamma$, we adopted $\gamma=1.9^{\prime\prime}$, which accurately reproduces the measured half-power diameter (HPD), defined as the diameter of the circle enclosing 50\% of focused photons, for FOXSI mirrors\cite{Fujii2026_pasp}, despite their focal lengths differing by a factor of eight.
Because the mirrors share the same fabrication technology, we assumed that the distribution of reflection-angle perturbations is independent of mirror diameter, total length, focal length, and grazing-incidence angle.
To evaluate the fundamental optical performance, we considered the mirrors alone, without installing light blockers, apertures, or other components.
We evaluated nested Wolter-I X-ray optics intended for installation on a small satellite approximately 500 mm on a side.
The design and simulation parameters are summarized in Table~\ref{tab:optic_parameters}.
The mirrors were arranged coaxially so that their optical axes and focal positions coincided.
The focal length was defined as the axial distance from the paraboloid--hyperboloid intersection plane to the final focus.
Hereafter, rays incident parallel to the optical axis are referred to as on-axis rays, and rays incident at an inclination to the optical axis as off-axis rays; the off-axis angle is denoted by $\theta_{\mathrm{off}}$.

As the baseline design, we adopted a Ni Wolter-I mirror with a focal length of 250 mm, a total length of 200 mm, and a diameter of 60 mm, based on mirror fabrication experience from the FOXSI project.
The focal length was selected so that the entire observing instrument, including the detector, would be shorter than 500 mm.
Wolter-I mirrors focus X-rays through two reflections from surfaces of revolution comprising a paraboloid and a hyperboloid.
As for the FOXSI mirrors, the lengths of the paraboloid and hyperboloid were determined by the geometrical condition that an on-axis ray reflected at the most upstream end of the paraboloid reaches the most downstream end of the hyperboloid.
For example, for a focal length of 250 mm and a total mirror length of 200 mm, the axial lengths are approximately 119 mm for the paraboloid and 81 mm for the hyperboloid, independent of mirror diameter.
This condition was applied to all mirror diameters and total lengths examined in this study.
To increase the effective area, we added mirrors with diameters of 20, 40, 80, and 100 mm, yielding a nested configuration of five shells.

We adopted a Ni density of $8.90\ \mathrm{g\,cm^{-3}}$ and used data from the X-Ray Database provided by the Center for X-Ray Optics (CXRO) to calculate reflectivity\cite{CXRO}.
For the mirror surface roughness, we adopted RMS = 3~\AA{}, based on measurements from the FOXSI mission\cite{Yamaguchi2023_rsi}.
The effect of surface roughness was included as a reduction in specular reflectivity; changes in the angular distribution of reflected rays due to surface scattering were not modeled.
Photons passing through a mirror and reaching the detector plane were excluded from the analysis.
For the mirror backsides, we assumed the same reflectivity and specular reflection as for the nominal reflecting surfaces and traced the reflected rays.
In actual electroformed mirrors, however, backside roughness is generally greater than that of the nominal reflecting surfaces, and surface scattering is expected to alter both the angular distribution of reflected rays and the intensity distribution on the detector plane.
To evaluate the energy dependence of effective area, we performed calculations from 0.1 to 8.0 keV in steps of 0.050 keV, generating $10^5$ photons at each energy.
The effective area was evaluated for on-axis incidence by multiplying the area of the photon generation region by the fraction of generated photons reaching the detector plane after the nominal two reflections.
The statistical uncertainties in the effective area were estimated assuming Poisson statistics for the number of detected photons.

We used HPD as the metric of imaging performance.
The detector pixel size was generally set to $2.5\ \mathrm{\mu m}$\cite{Hagino2025_SPIE}, corresponding to an angular scale of approximately $2.1^{\prime\prime}$ per pixel at a focal length of 250 mm.
To calculate HPD, we adopted the point of maximum intensity as the integration center and fixed the integration radius at 2 mm (approximately $27.5^\prime$).
For the evaluation of imaging performance at large off-axis angles, where the image is sufficiently extended, we used a pixel size of 25~$\mu$m for $\theta_{\rm off}>30'$.
In this case, the integration radius used to calculate HPD was also fixed at 2 mm, regardless of pixel size.
The diameter of the circle enclosing 50\% of the total photons within this integration region was converted to an angle and defined as the HPD.
We evaluated imaging performance in three ways. First, at a fixed photon energy of 0.5 keV, we investigated its off-axis-angle dependence at 12 points between $\theta_{\mathrm{off}}=0^\prime$ and $60^\prime$.
Second, we compared the energy dependence of HPD at photon energies of 0.5, 1.0, 2.0, and 4.0 keV.
Third, at a fixed photon energy of 0.5 keV, we evaluated the effect of total mirror length on imaging performance by varying the length among 200, 100, and 50 mm.

\begin{table}[htbp]
  \centering
  \caption{Design and simulation parameters of the Wolter-I mirror system.}
  \label{tab:optic_parameters}
  \vspace{2mm}
  \begin{tabular}{ll}
\hline
    \textbf{Parameter} & \textbf{Value} \\
\hline
    Optics type         & Wolter-I \\
    Focal length       & 250~mm \\
    Total axial mirror length      & 50, 100, 200~mm (paraboloid+hyperboloid) \\
    Mirror diameter           & 20, 40, 60, 80, 100~mm \\
    Material           & Ni \\
    Surface roughness  & 3 \AA~(RMS) \\
    Energy range for effective area calculations       & 0.1--8.0~keV (0.05 keV step) \\
    Off-axis angle     & 0, 1, 2, 3, 5, 10, 15, 20, 25, 30, 45, 60 arcmin \\
\hline
  \end{tabular}
\end{table}
\section{RESULTS}
\subsection{Effective Area}
\begin{figure}[H]
    \centering
    \includegraphics[width = 0.7\columnwidth]{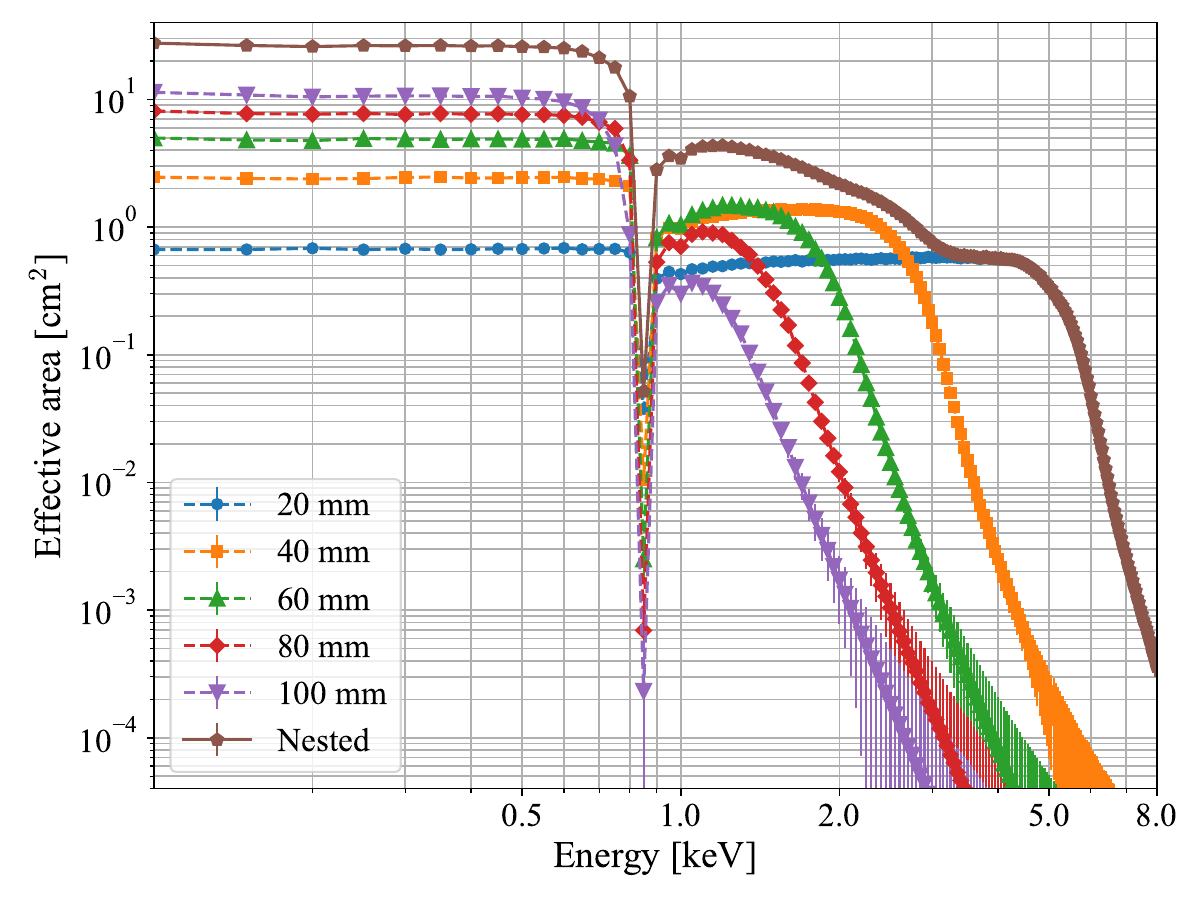}
    \caption{Energy dependence of the on-axis effective area for individual and nested Ni Wolter-I mirrors with a focal length of 250 mm, a total mirror length of 200 mm, and diameters of 20, 40, 60, 80, and 100 mm.
    The circles, squares, upward-pointing triangles, diamonds, and downward-pointing triangles represent mirror diameters of 20, 40, 60, 80, and 100 mm, respectively, while the stars represent the complete nested optics.
    The assumed surface roughness is 3~\AA\ (RMS).
    The error bars represent $1\sigma$ statistical uncertainties.}
    \label{fig:f250_ni_evscan}
\end{figure}

Figure~\ref{fig:f250_ni_evscan} shows the energy dependence of the on-axis effective area for a total mirror length of 200 mm.
In addition to the effective area of each individual mirror diameter, the combined effective area of all five mirrors is shown.
The total effective areas at 0.5, 1.0, and 2.0 keV were 26, 3.4, and 2.2 $\mathrm{cm^2}$, respectively.
The pronounced decrease near 0.8 keV is caused by the Ni L-shell absorption edges.
The effective area decreases sharply above approximately 5 keV for the 20 mm diameter mirror and approximately 1.3 keV for the 100 mm diameter mirror, indicating that the decrease occurs at lower energies for larger-diameter mirrors.
This is because the grazing-incidence angle increases with mirror diameter, reducing the critical energy for total external reflection.
Indeed, the grazing-incidence angles for the 20, 40, 60, 80, and 100 mm diameter mirrors are $0.57^\circ$, $1.14^\circ$, $1.71^\circ$, $2.27^\circ$, and $2.83^\circ$, respectively.
Consequently, larger-diameter mirrors make substantial contributions to the total effective area at low energies, whereas the relative contribution of smaller-diameter mirrors increases at higher energies.

To evaluate the effect of surface roughness, we compared the effective reflectivity for two reflections from the paraboloid and hyperboloid between RMS = 3~\AA{} and an ideal surface (RMS = 0~\AA{}).
The energies at which the reflectivity decreased by 10\% relative to the ideal surface were approximately 8.0 keV for the 20 mm diameter mirror and 1.6 keV for the 100 mm diameter mirror.
By comparison, the corresponding critical energies for total external reflection are approximately 5.0 and 1.3 keV, respectively.
Thus, for both mirrors, the energy at which surface roughness reduces reflectivity by 10\% is higher than the critical energy for total external reflection; in this energy range, the effective area has already decreased substantially because the total-reflection condition is no longer satisfied.
Therefore, the effect of the assumed RMS = 3~\AA{} surface roughness on effective area is relatively small compared with that of the critical energy for total external reflection.

Because the energy step in these calculations was 0.050 keV, the sharp structure near the Ni L-shell absorption edges was not fully resolved.
A finer energy grid is therefore required for a detailed evaluation of effective area near the absorption edges.

\subsection{Imaging Performance}
In this section, we describe the dependence of imaging performance on off-axis angle, photon energy, and total mirror length.
\subsubsection{Off-axis Angle Dependence}
\begin{figure}[H]
    \centering
    \includegraphics[width=0.499\linewidth]{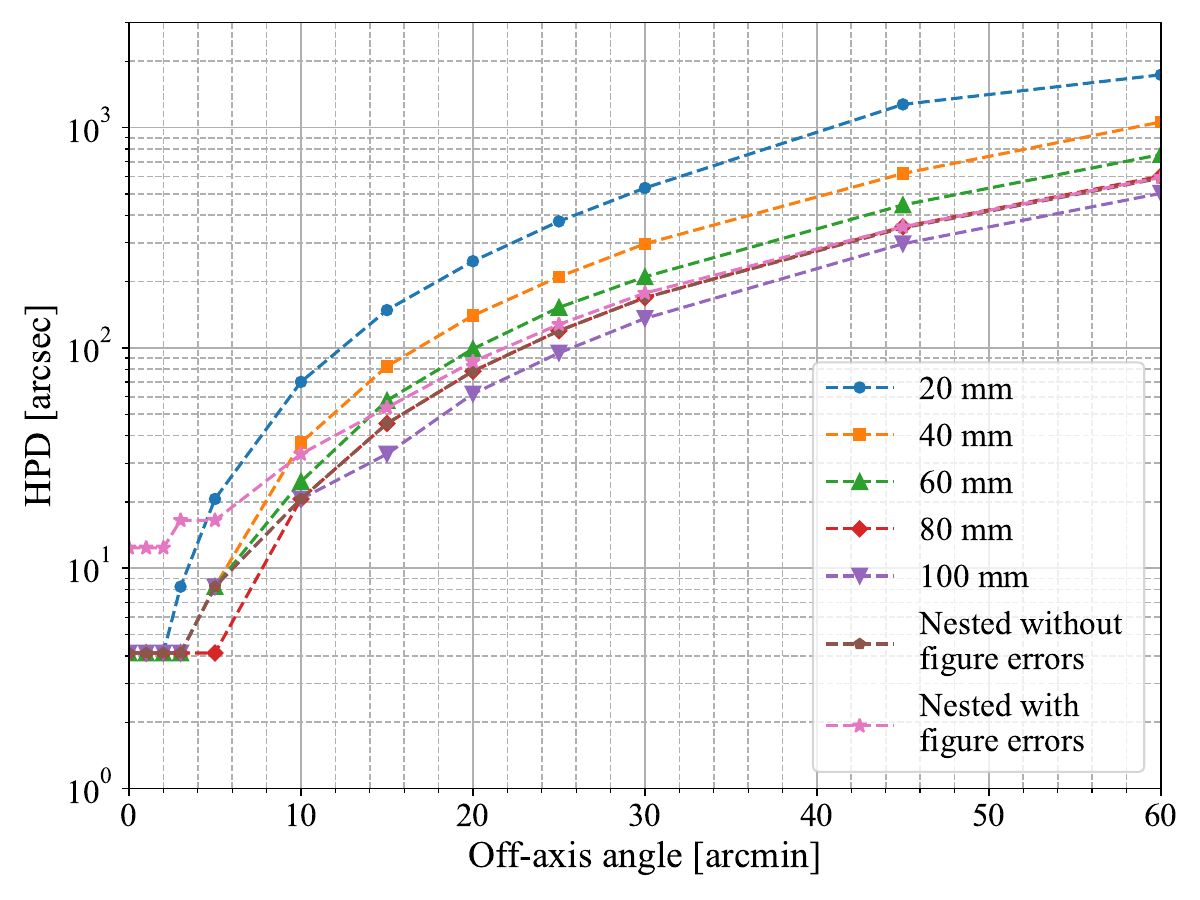}\hfill
    \includegraphics[width=0.499\linewidth]{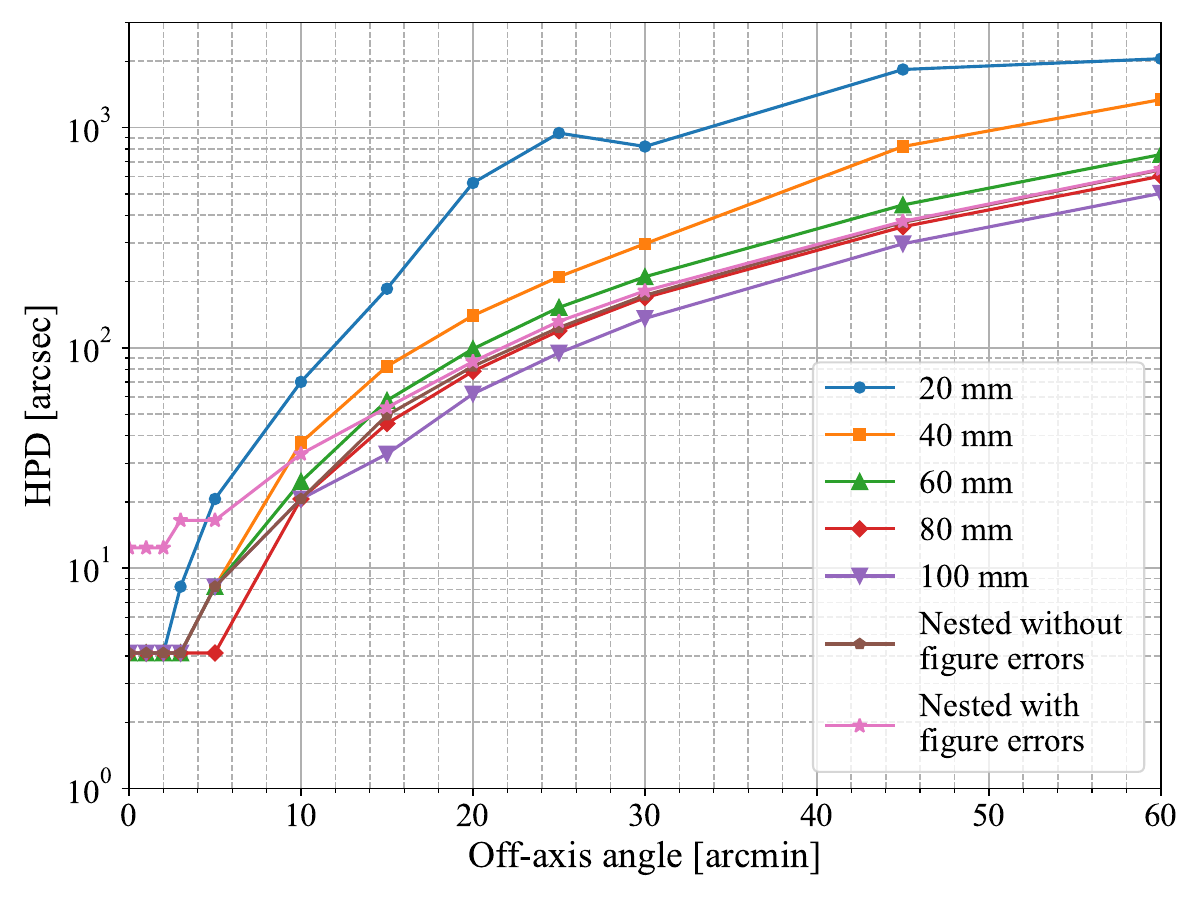}
    \caption{Off-axis angle dependence of the HPD for individual and nested Ni Wolter-I mirrors with a focal length of 250 mm, a total mirror length of 200 mm, and diameters of 20, 40, 60, 80, and 100 mm at a photon energy of 0.5 keV.
    The left and right panels show the results for double-bounce rays only and all rays including stray light, respectively.
    The circles, squares, upward-pointing triangles, diamonds, and downward-pointing triangles represent mirror diameters of 20, 40, 60, 80, and 100 mm, respectively.
    The brown pentagons and magenta stars represent the results for the nested mirrors without and with axial figure errors, respectively.}
    \label{fig:f250_off-axis_dependence}
\end{figure}

Figure~\ref{fig:f250_off-axis_dependence} shows the off-axis-angle dependence of imaging performance (HPD).
Here, we define double-bounce rays as photons that reach the detector plane after one reflection each from the paraboloid and hyperboloid.
Photons that reach the detector plane without undergoing the nominal two reflections are referred to as stray light.
The left panel of Fig.~\ref{fig:f250_off-axis_dependence} shows HPDs calculated using double-bounce rays only, while the right panel shows HPDs including stray light.
For the nested optics, we also show results incorporating axial figure errors.

We first consider the results for double-bounce rays only.
Without figure errors, the HPD near the optical axis is approximately $4^{\prime\prime}$ and is primarily limited by the assumed detector pixel size.
Indeed, increasing the detector pixel size from 2.5 to 10 $\mu$m increased the HPD near the optical axis because of pixel discretization.
At larger off-axis angles, however, the change in HPD was small, and the trends in imaging degradation due to geometrical aberrations and stray light remained nearly unchanged.
The HPD also increases with off-axis angle $\theta_{\mathrm{off}}$, but the rate of increase depends strongly on mirror diameter.
For example, at $\theta_{\mathrm{off}}=10^\prime$, the HPDs of the 20 and 100 mm diameter mirrors were approximately $70^{\prime\prime}$ and $21^{\prime\prime}$, respectively, while that of the complete nested optics was approximately $21^{\prime\prime}$.
This result indicates that smaller-diameter mirrors exhibit greater geometrical image broadening with increasing off-axis angle and thus more rapid degradation of imaging performance.
Wolter-I optics are designed to be free of geometrical aberrations for on-axis incident rays.
For off-axis incidence, however, the propagation directions of double-bounce rays differ depending on their axial and azimuthal reflection positions, resulting in a spread of photon arrival positions on the detector plane.
This geometrical image broadening depends not only on mirror diameter and focal length but also on the axial length of the mirror.
In particular, smaller-diameter mirrors have smaller nominal grazing-incidence angles, so the relative change in grazing-incidence angle for a given off-axis angle is larger.
The influence of total mirror length on imaging performance is discussed in detail in Section~\ref{subsubsec:mirrortotallength}.
Meanwhile, the on-axis effective areas at 0.5 keV are approximately 0.7 $\mathrm{cm^2}$ for the 20 mm diameter mirror and 10.2 $\mathrm{cm^2}$ for the 100 mm diameter mirror, indicating that larger-diameter mirrors contribute more strongly to the total effective area.
Thus, in the low-energy range where larger-diameter mirrors retain sufficiently high reflectivity, the imaging performance of the complete nested optics is strongly influenced by the imaging characteristics of the larger-diameter mirrors.

\begin{figure}[H]
    \centering
    \includegraphics[width = 0.9\columnwidth]{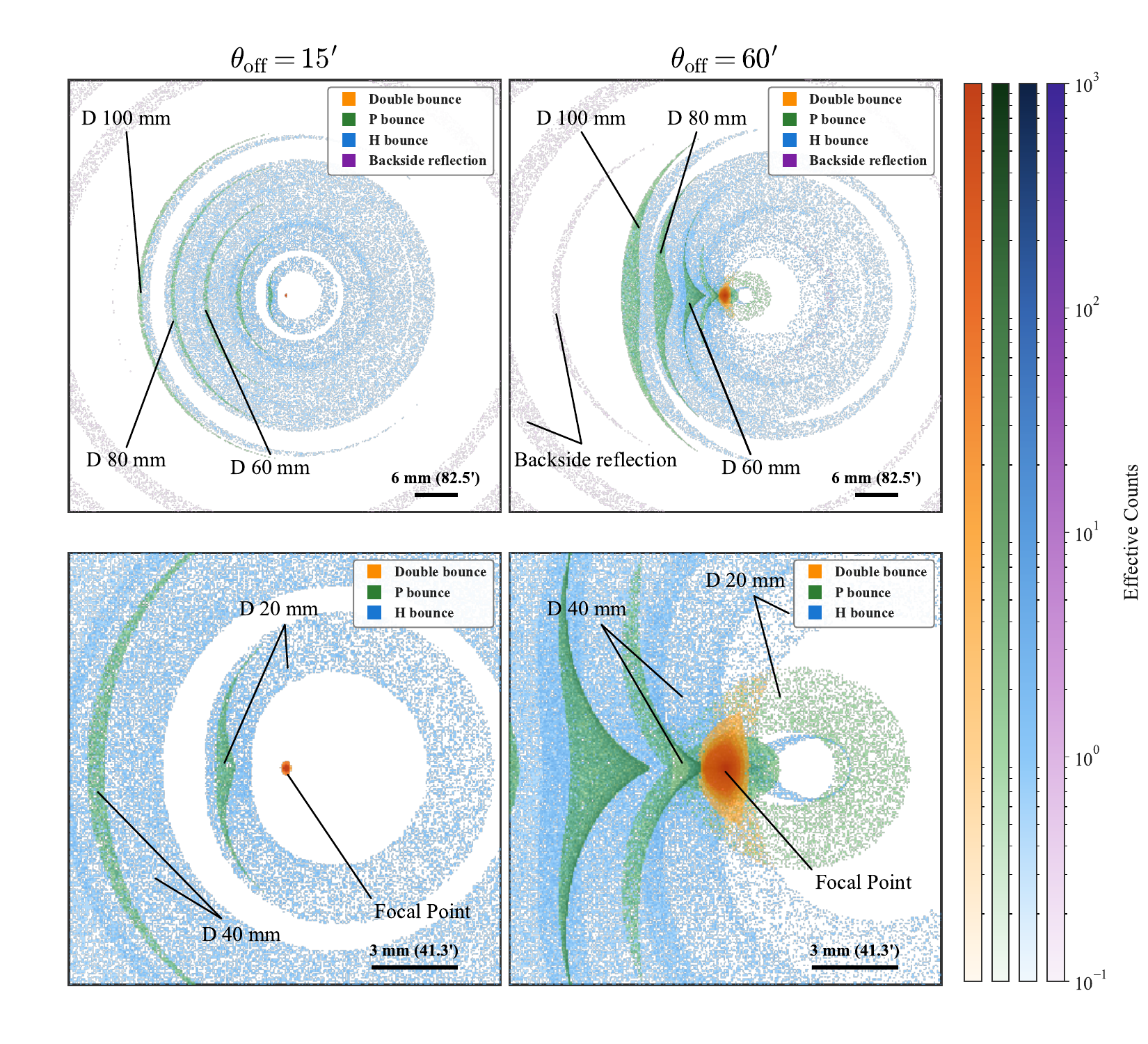}
    \caption{Simulated focal plane images for the nested Wolter-I mirrors with diameters of 20, 40, 60, 80, and 100 mm at $\theta_{\mathrm{off}}$ of $15^\prime$ (left) and $60^\prime$ (right) for a photon energy of 0.5 keV.
    Image blurring due to axial figure errors is not taken into account.
    The top panels show the wide-field views, and the bottom panels show the zoomed-in views around the focal point.
    The colors represent the ray components: double-bounce rays (orange), single reflections from the paraboloid (P bounce, green) and hyperboloid (H bounce, blue), and backside reflections (purple).
    For visual clarity, the images are binned with a pixel size of 50~$\mu$m.}
    \label{fig:det_image_phi20_high_off_axis}
\end{figure}

We next consider the results including stray light.
Under off-axis illumination, photons that do not undergo the nominal two reflections may reach the image region on the detector plane and overlap with double-bounce rays.
Comparison of the two panels of Fig.~\ref{fig:f250_off-axis_dependence} shows an increase in HPD due to stray light at large off-axis angles, particularly for the 20 and 40 mm diameter mirrors.
This indicates that, in addition to the geometrical spread of double-bounce rays, the spatial distribution of stray light plays an important role in the degradation of off-axis imaging performance.
To investigate the spatial distribution of stray light and its off-axis-angle dependence in more detail, Fig.~\ref{fig:det_image_phi20_high_off_axis} shows
the photon distributions on the detector plane at $\theta_{\mathrm{off}}=15^\prime$ and $60^\prime$.
Axial figure errors are not included in this figure.
Here, in addition to double-bounce rays, we distinguish photons reflected only by the paraboloid (P-bounce), photons reflected only by the hyperboloid (H-bounce), and photons reflected from the mirror backsides.
By identifying components originating from mirrors with diameters of 20, 40, 60, 80, and 100 mm, we evaluated the spatial distribution and diameter dependence of stray light.
At $\theta_{\mathrm{off}}=15^\prime$, double-bounce rays are relatively concentrated near the focus, whereas stray light from single reflections extends into arcs or rings, with the two components remaining largely spatially separated.
Stray light originating from different mirror diameters also occupies different regions, exhibiting characteristic spatial structures that depend on reflection path and mirror diameter.
For example, stray light from smaller-diameter mirrors tends to lie closer to the image positions of double-bounce rays.
At $\theta_{\mathrm{off}}=60^\prime$, the distribution of double-bounce rays becomes asymmetrically extended, while the P-bounce and H-bounce stray-light distributions become more complex.
In particular, double-bounce rays overlap spatially with the P-bounce component near the focus, and the P-bounce and H-bounce stray-light components also overlap with each other.
Consequently, at large off-axis angles, it becomes difficult to separate double-bounce rays from stray light, or to distinguish different stray-light components, using detector-plane positions alone.
Stray light from backside reflections is distributed mainly away from the focus.
In particular, as shown in the lower panels of Fig.~\ref{fig:det_image_phi20_high_off_axis}, stray light originating from the 20 mm diameter mirror also falls within the integration region used to calculate HPD at large off-axis angles.
This suggests that stray light from smaller-diameter mirrors can make an important contribution when evaluating the imaging performance of the complete nested optics.
These changes in photon distribution have important consequences for evaluating imaging performance including stray light. In particular, at large off-axis angles, stray light overlaps spatially with double-bounce rays and is distributed over a wide area, so the fraction of photons included in the HPD calculation depends on the integration radius.
Furthermore, because the reflectivity for each reflection path depends on photon energy, the relative contributions of double-bounce rays and stray light also vary with energy.
Thus, HPD including stray light is expected to depend not only on off-axis angle but also on photon energy and integration radius.
The energy dependence is discussed in detail in the following Section~\ref{subsub:energy-dependence}.

Near the optical axis, image broadening due to figure errors dominates, and the effect of pixel discretization becomes relatively small.
At an off-axis angle of $20^\prime$, however, the difference in HPD with and without figure errors is only approximately 10\%, and geometrical aberrations intrinsic to the Wolter-I geometry dominate at larger off-axis angles.
This trend is observed both with and without stray light.

Finally, to examine the applicability of an existing empirical formula to ultra-short-focal-length Wolter-I optics, we compared our simulation results with a previous empirical formula for off-axis imaging performance\cite{Chase1972}.
That study modeled ray-tracing simulation results for various design parameters using an empirical formula.
Although the nominal grazing-incidence angles of the optics considered here lie within the range examined in the previous study, that study considered off-axis angles only up to $30^\prime$, whereas our analysis extends to larger angles.
Furthermore, the ratio of paraboloid length to focal length in our design is larger than the range investigated in the previous study.
We therefore extrapolated the empirical formula to these design conditions and evaluated its applicability.
For this comparison, we considered only double-bounce rays, excluding figure errors and stray light.
First, we compared HPDs calculated from photons within the 2 mm integration radius adopted in this study with HPDs converted from the previous empirical formula.
Near the optical axis, pixel discretization affected the results, and this effect could not be completely eliminated even when the pixel size was reduced to 0.05 $\mu$m.
At off-axis angles of $2^\prime$ and above, where discretization effects are relatively small, the two results agreed within approximately 30\%.
At large off-axis angles, however, some double-bounce rays fall outside the integration region, making the calculated HPD sensitive to the integration radius.
Next, following the previous study, we evaluated the image spread $\sigma_D$ from the arrival positions of all double-bounce photons without imposing an integration radius and compared it with the empirical formula.
The empirical formula systematically underestimated our simulation results, with differences of up to approximately 30\%, particularly near the optical axis.
We therefore introduced a correction factor $A$ into the term proportional to $\tan^2\theta/\tan\alpha$ in the empirical formula and fitted the results for all five mirror diameters simultaneously, obtaining $A\simeq1.18$.
With this correction, the differences from the simulation results were within approximately 20\% over the entire investigated range, including angles near the optical axis.

These results indicate that the existing empirical formula broadly reproduces the basic trends in off-axis imaging performance even for ultra-short-focal-length optics outside the parameter range of the previous study, and that introducing a correction factor improves its predictive accuracy.
However, this correction factor was obtained for the design conditions examined here, and its applicability to other optical systems requires further verification.
\subsubsection{Energy Dependence} 
\label{subsub:energy-dependence}
\begin{figure}[H]
    \centering
    \includegraphics[width = 0.7\columnwidth]{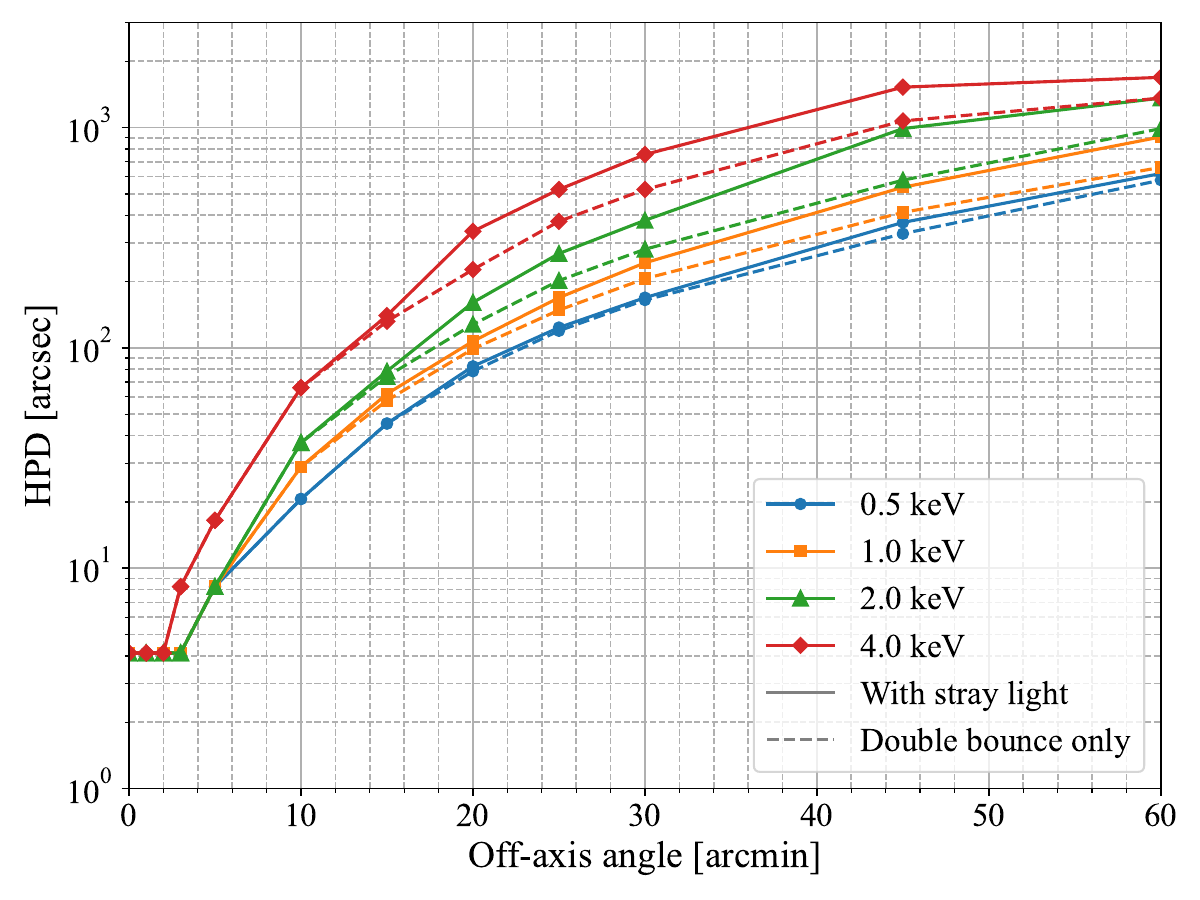}
    \caption{Energy dependence of the HPD for the nested Ni Wolter-I mirrors with a focal length of 250 mm, a total mirror length of 200 mm, and diameters of 20, 40, 60, 80, and 100 mm at photon energies of 0.5, 1.0, 2.0, and 4.0 keV.
    The circles, squares, upward-pointing triangles, and diamonds represent photon energies of 0.5, 1.0, 2.0, and 4.0 keV, respectively.
    The solid lines represent all rays including stray light, whereas the dashed lines represent double-bounce rays only.
    Figure errors are not included.
    The HPD values are calculated using a pixel size of 2.5~$\mu$m for $\theta_{\mathrm{off}}\leq30^\prime$ and 25~$\mu$m for $\theta_{\mathrm{off}}>30^\prime$, with a fixed integration radius of 2 mm.}
    \label{fig:f1250_off-axis_ev_dep}
\end{figure}

Figure~\ref{fig:f1250_off-axis_ev_dep} shows the off-axis-angle dependence of the HPD of the complete nested optics at photon energies of 0.5, 1.0, 2.0, and 4.0 keV.
We present results for double-bounce rays only and for all rays including stray light.
Figure errors are not included here.

At $\theta_{\mathrm{off}}=10^\prime$, the HPD tended to increase with photon energy, regardless of whether stray light was included.
For example, the HPD increased by a factor of approximately three, from $21^{\prime\prime}$ at 0.5 keV to $66^{\prime\prime}$ at 4.0 keV.
The energy dependence of the HPD for double-bounce rays can be explained primarily by changes in the fractional contribution of each mirror diameter to the total effective area.
As photon energy increases, the reflectivity of larger-diameter mirrors with larger grazing-incidence angles decreases, increasing the relative contribution of smaller-diameter mirrors.
As shown in the preceding section, smaller-diameter mirrors exhibit greater degradation of imaging performance with increasing off-axis angle.
Consequently, the geometrical spread of double-bounce rays from the complete nested optics becomes larger at higher energies, leading to an increased HPD.

For $\theta_{\mathrm{off}}\gtrsim15^\prime$, the HPDs including stray light begin to differ from those calculated using double-bounce rays only.
In particular, at $\theta_{\mathrm{off}}=20^\prime$--$30^\prime$, the increase in HPD due to stray light is more pronounced at 2.0 and 4.0 keV than at 0.5 and 1.0 keV.
As shown in Fig.~\ref{fig:f250_ni_evscan}, the on-axis effective area is dominated by the 40 mm diameter mirror at 2.0 keV and by the 20 mm diameter mirror at 4.0 keV.
As shown in the preceding section, stray light from smaller-diameter mirrors lies closer to the double-bounce image position; in particular, stray light from the 20 mm diameter mirror also falls within the integration region used to calculate HPD.
Therefore, the increasing relative contribution of smaller-diameter mirrors at higher energies is also considered to be associated with the increase in HPD caused by stray light.
We further compared photon counts for different reflection paths at 1.0 and 4.0 keV for $\theta_{\mathrm{off}}=20^\prime$.
Within an integration radius of 2 mm, increasing photon energy reduced the number of double-bounce photons by approximately an order of magnitude and substantially reduced the number reflected only by the hyperboloid, whereas the number reflected only by the paraboloid showed little change.
This can be understood from the fact that the representative grazing-incidence angles for paraboloid-only and hyperboloid-only reflections are approximately one-half and twice the nominal grazing-incidence angle for double-bounce rays, respectively, and that the efficiency of double-bounce reflection is determined by the product of the two reflectivities.
Consequently, the fraction of double-bounce rays among all photons within the integration region decreased from approximately 95\% at 1.0 keV to approximately 70\% at 4.0 keV, increasing the relative contribution of paraboloid-only reflections.
Thus, even if the absolute stray-light flux decreases at higher energies, the double-bounce flux may decrease more rapidly, increasing the relative stray-light contribution and, in some cases, causing more pronounced HPD degradation.

These results suggest that the degradation of off-axis imaging performance of nested optics at higher energies is related not only to the greater geometrical spread of double-bounce rays resulting from the increasing relative contribution of smaller-diameter mirrors, but also to the increasing relative contribution of stray light arising from differences in grazing-incidence angles and numbers of reflections among the various reflection paths.
In particular, suppressing stray light from paraboloid-only reflections is important for improving imaging performance at higher energies.

\subsubsection{Mirror Length Dependence} 
\label{subsubsec:mirrortotallength}
\begin{figure}[H]
    \centering
    \includegraphics[width=0.5 \linewidth]{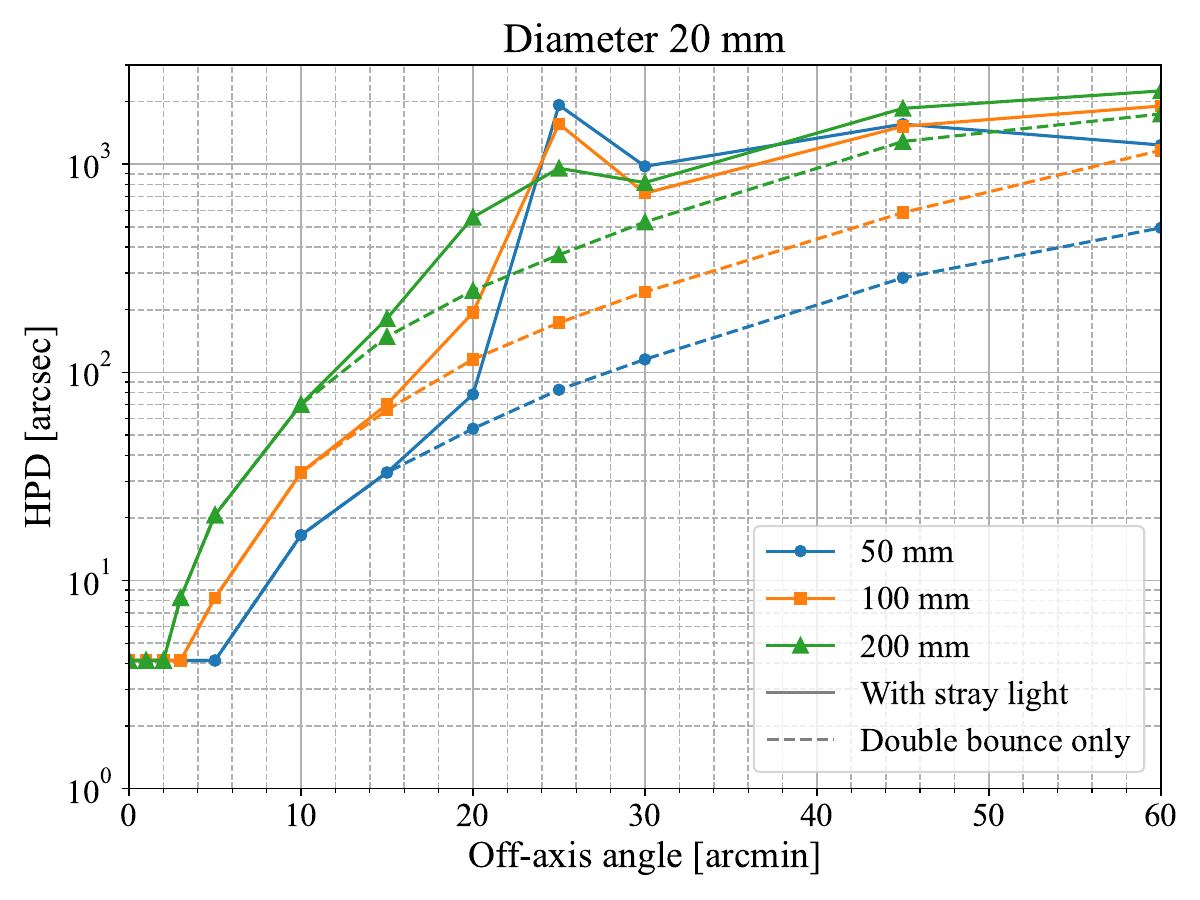}\\[3mm]
    
    \includegraphics[width=0.5\linewidth]{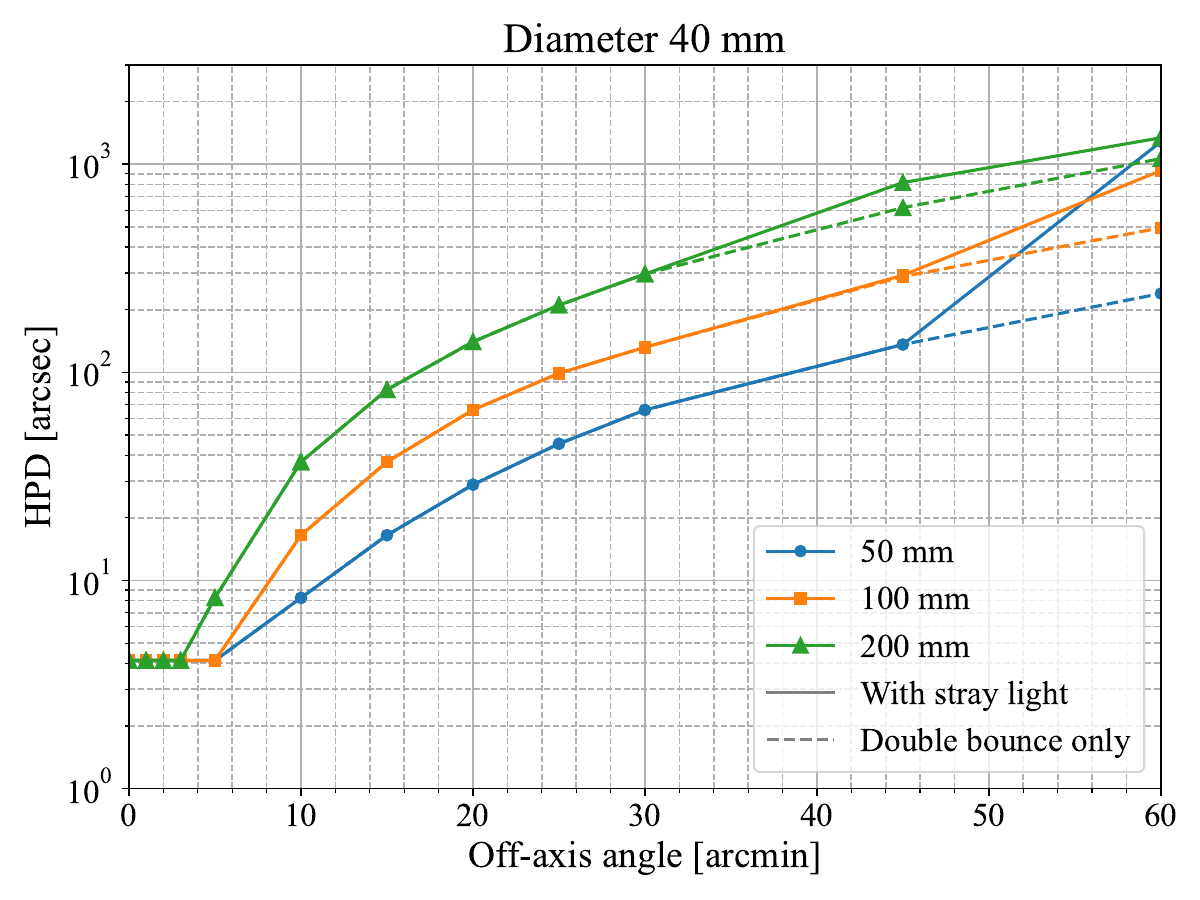}%
    \hfill
    \includegraphics[width=0.5\linewidth]{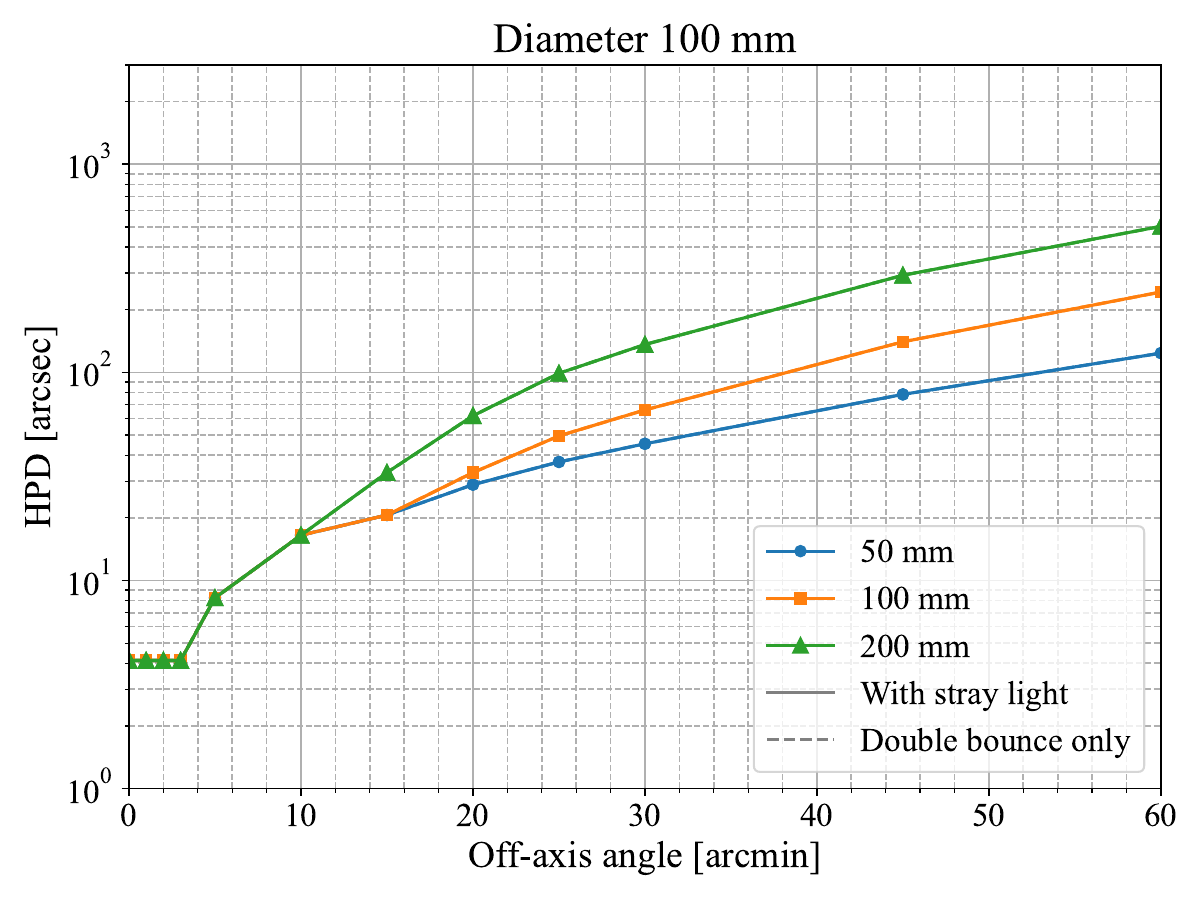}
    
    \caption{HPD as a function of off-axis angle for Wolter-I mirrors with a focal length of 250 mm and total mirror lengths of 50, 100, and 200 mm at a photon energy of 0.5 keV.
    Figure errors are not included.
    The top, bottom-left, and bottom-right panels show the results for mirror diameters of 20, 40, and 100 mm, respectively.
    The circles, squares, and upward-pointing triangles represent total mirror lengths of 50, 100, and 200 mm, respectively.
    The solid lines represent all rays including stray light, whereas the dashed lines represent double-bounce rays only.}
    \label{fig:f250_HPD_phi20-40-100}
\end{figure}

As shown in the preceding sections, off-axis imaging performance of Wolter-I optics is affected by both geometrical broadening of double-bounce rays and superposed stray light.
Under off-axis incidence, photon arrival positions on the detector plane vary with the axial positions of reflections from the paraboloid and hyperboloid.
Shortening the total mirror length, thereby restricting the range of possible meridional reflection positions, is therefore expected to suppress geometrical image broadening.
On the other hand, changing the lengths of the paraboloid and hyperboloid when the total mirror length is varied also changes the geometrical conditions under which nominal double reflections and single reflections occur.
Thus, total mirror length also affects the relative contributions and spatial distributions of double-bounce rays and stray light.
To quantify the effect of total mirror length on off-axis imaging performance, we fixed the photon energy at 0.5 keV and varied the total mirror length among 50, 100, and 200 mm.
The lengths of the paraboloid and hyperboloid for each mirror were determined according to the geometrical condition described in Section~\ref{sec:simulation}.
Figure~\ref{fig:f250_HPD_phi20-40-100} shows the off-axis-angle dependence of HPD for each total mirror length.
Figure errors are not included here.

We first examine the results for the 20 mm diameter mirror (top panel).
At $\theta_{\mathrm{off}}=20^\prime$, for total mirror lengths of 50, 100, and 200 mm,
the HPDs for double-bounce rays only were approximately 54, 116, and 248$^{\prime\prime}$, respectively, while the HPDs including stray light were approximately 78, 194, and 557$^{\prime\prime}$, respectively
.
In both cases, the HPD decreased systematically with decreasing total mirror length.
This result demonstrates that shortening the mirror is effective in suppressing the geometrical spread of double-bounce rays.
For total mirror lengths of 50 and 100 mm, however, the HPD including stray light increased sharply near $\theta_{\mathrm{off}}=25^\prime$.
Because no such abrupt increase is observed in the HPD for double-bounce rays only, shown by dashed lines, this behavior is attributed to changes in the relative contribution and spatial distribution of stray light within the integration region used to calculate HPD.
Thus, stray light can partially or completely offset the improvement in double-bounce imaging performance achieved by shortening the mirror.

For the 40 mm diameter mirror at $\theta_{\mathrm{off}}=20^\prime$, the HPDs were approximately 140, 66, and 29$^{\prime\prime}$ for total mirror lengths of 200, 100, and 50 mm, respectively, regardless of whether stray light was included, confirming improved imaging performance with decreasing mirror length.
However, an increase in HPD due to stray light was observed at $\theta_{\mathrm{off}}=45^\prime$ for the 200 mm mirror and also at $\theta_{\mathrm{off}}=60^\prime$ for the 100 and 50 mm mirrors.
Furthermore, as for the 20 mm diameter mirror, at the larger off-axis angle of $\theta_{\mathrm{off}}=60^\prime$, stray-light contributions could partially or completely offset the improvement in double-bounce imaging performance achieved by shortening the mirror.

For the 100 mm diameter mirror (bottom-right panel), by contrast, little difference in HPD among the total mirror lengths was observed for $\theta_{\rm off}\lesssim10'$.
As shown in the preceding section, stray light from larger-diameter mirrors is distributed far from the double-bounce image center, so its contribution within the integration region used to calculate HPD is small.
Consequently, HPD degradation caused by superposed stray light is less pronounced than for smaller-diameter mirrors.
At larger off-axis angles, however, the improvement in HPD obtained by shortening the mirror becomes more apparent; at $\theta_{\rm off}=60'$, reducing the total mirror length from 200 to 50 mm reduced the HPD to approximately one-quarter of its original value.

These results show a tendency for the off-axis angle at which shortening the mirror noticeably improves imaging performance to increase with mirror diameter.
On the other hand, imaging performance including stray light also depends on the relative contributions and spatial distributions of double-bounce rays and stray light.
Changes in effective area accompanying a reduction in total mirror length must also be considered.
Therefore, optimizing the total mirror length for each diameter while accounting for effective area, off-axis imaging performance, and stray-light contributions is important in designing ultra-short-focal-length Wolter-I optics.

\section{CONCLUSION}
In this study, we performed ray-tracing simulations of nested Wolter-I optics with a focal length of 250 mm and quantitatively evaluated their effective area and imaging performance, toward the development of compact X-ray imaging spectrometers for small satellites approximately 500 mm on a side.

For optics comprising five shells with diameters of 20, 40, 60, 80, and 100 mm, a focal length of 250 mm, and a total mirror length of 200 mm, the effective areas at 0.5, 1.0, and 2.0 keV were 26, 3.4, and 2.2 $\mathrm{cm^2}$, respectively.
Owing to the trade-off between the geometrical aperture area of each shell and the critical energy for total external reflection, larger-diameter mirrors contribute substantially to the total effective area at lower energies, while smaller-diameter mirrors become more important at higher energies.

For imaging performance, the HPD increased with off-axis angle, with particularly pronounced geometrical image broadening for smaller-diameter mirrors.
At $\theta_{\mathrm{off}}=10^\prime$ and 0.5 keV, the HPDs of the 20 and 100 mm diameter mirrors were approximately $70^{\prime\prime}$ and $21^{\prime\prime}$, respectively, and that of the complete nested optics was approximately $21^{\prime\prime}$.
When figure errors were included, they dominated imaging performance near the optical axis, whereas geometrical image broadening and stray-light contributions became relatively more important with increasing off-axis angle.
A pronounced energy dependence of imaging performance was also found for the complete nested optics.
At $\theta_{\mathrm{off}}=10^\prime$, the HPD increased from $21^{\prime\prime}$ at 0.5 keV to $66^{\prime\prime}$ at 4.0 keV.
This is because the contribution of larger-diameter mirrors decreases with increasing photon energy, while the relative contribution of smaller-diameter mirrors with poorer off-axis imaging performance increases.
We also showed that differences in grazing-incidence angle and number of reflections among the reflection paths increase the relative contribution of stray light from paraboloid-only reflections at higher energies, sometimes causing pronounced degradation of off-axis imaging performance.
Regarding the dependence on total mirror length, we confirmed that shortening the mirror effectively suppresses geometrical image broadening of double-bounce rays.
For the 20 mm diameter mirror at $\theta_{\mathrm{off}}=20^\prime$, shortening the total mirror length from 200 to 50 mm improved the HPD including stray light from approximately $557^{\prime\prime}$ to $78^{\prime\prime}$.
On the other hand, changing the total mirror length also affects the relative contributions and spatial distributions of double-bounce rays and stray light.
Consequently, at large off-axis angles, superposed stray light can cause abrupt increases in HPD and may offset the improvement in imaging performance achieved by shortening the mirror.
These results indicate that, when designing ultra-short-focal-length nested X-ray optics, it is important to optimize the mirror length individually for each diameter, considering effective area, off-axis imaging performance, and stray-light contributions according to the required energy band and field of view.
In future work, we will further optimize the design by accounting for changes in effective area accompanying shorter mirrors and evaluate the effectiveness of stray-light suppression using precollimators and other components.
We will also incorporate these results into COMIX, a project to develop high-sensitivity X-ray imaging instruments for small flight platforms, advance the development of flight hardware, and use the resulting capabilities to define specific scientific missions.
Potential applications of COMIX range from observations of the Earth and the Sun to astronomical observations of bright stars and black holes, as well as deployment aboard planetary exploration spacecraft.

\subsection*{Disclosures}
The authors declare that there are no financial interests, commercial affiliations, or other potential conflicts of interest that could have influenced the objectivity of this research or the writing of this paper.

\subsection* {Code, Data, and Materials Availability} 
The datasets generated and/or analyzed during the current study are available from the corresponding author on reasonable request.

\acknowledgments 
This work was supported by Grants-in-Aid for Scientific Research (KAKENHI) from the Japan Society for the Promotion of Science (JSPS) under Grant Numbers JP25K01012 and JP22K18274 and by the JST FOREST Program (Grant Number JPMJFR2369, Japan), both awarded to I.M. Additional support was provided by JST SPRING (Grant Number JPMJSP2125). M.Y. acknowledges financial support from the Iwadare Scholarship Foundation. K.S. and K.A. acknowledge financial support from the "THERS Make New Standards Program for the Next Generation Researchers." 


\begin{spacing}{2}   

 
\bibliography{references}   

@article{Mitsuishi2026_pasp,
  author        = {Mitsuishi, Ikuyuki and Yoshida, Yusuke and Ampuku, Kazuki and Yoshihara, Makoto and Yoshihira, Keitoku and Kano, Tetsuo and Ishida, Naoki and Sakuta, Koki and Narukage, Noriyuki and Tamura, Keisuke and Miyata, Kikuko and Yamaguchi, Gota and Takano, Hidekazu and Kohmura, Yoshiki and Mohri, Shutaro and Kume, Takehiro and Matsuzawa, Yusuke and Imamura, Yoichi and Saito, Takahiro and Hiraguri, Kentaro and Hashizume, Hirokazu and Mimura, Hidekazu},
  title         = {{Advancing Electroformed X-ray Optics Bridging Synchrotron Radiation Technology and Space Astronomy: Improved Figure Accuracy and X-ray Imaging Performance}},
  journal       = {Publications of the Astronomical Society of the Pacific},
  year          = {2026},
  note          = {accepted, arXiv:2611.20343},
  eprint        = {2611.20343},
  archivePrefix = {arXiv},
  primaryClass  = {astro-ph.IM},
  doi           = {10.48550/arXiv.2611.20343}
}

@article{Chase1972,
  author    = {VanSpeybroeck, L. P. and Chase, R. C.},
  title     = {Design Parameters of Paraboloid-Hyperboloid Telescopes for {X}-ray Astronomy},
  journal   = {Applied Optics},
  volume    = {11},
  number    = {2},
  pages     = {440--445},
  year      = {1972},
  month     = {Feb},
  doi       = {10.1364/AO.11.000440},
  publisher = {Optica Publishing Group}
}

@article{Weisskopf2002_PASP,
    author = {Weisskopf, Martin C. and Brinkman, Bert and Canizares, Claude and Garmire, Gordon and Murray, Stephen and Van Speybroeck, Leon P.},
    title = "{An Overview of the Performance and Scientific Results from the Chandra X-Ray Observatory}",
    journal = {Publications of the Astronomical Society of the Pacific},
    volume = {114},
    number = {791},
    pages = {1--24},
    year = {2002},
    month = {01},
    doi = {10.1086/338108},
    url = {https://doi.org/10.1086/338108}
}

@inproceedings{Krucker2009_SPIE,
  author    = {Krucker, S{\"a}m and Christe, Steven and Glesener, Lindsay and McBride, Stephen and Turin, Paul and Glaser, David and Saint-Hilaire, Pascal and Delory, Gregory and Lin, Robert P. and Gubarev, Mikhail and others},
  title     = {The {Focusing} {Optics} {X-ray} {Solar} {Imager} ({FOXSI})},
  booktitle = {Solar Physics and Space Weather Instrumentation III},
  volume    = {7437},
  pages     = {743705},
  publisher = {SPIE},
  year      = {2009},
  doi       = {10.1117/12.827950},
  url       = {https://doi.org/10.1117/12.827950}
}

@article{Yamaguchi2023_rsi,
    author = {Yamaguchi, Gota and Matsuzawa, Yusuke and Kume, Takehiro and Imamura, Yoichi and Miyashita, Hiroaki and Ito, Akinari and Sakuta, Koki and Ampuku, Kazuki and Fujii, Ryuto and Hiraguri, Kentaro and Hashizume, Hirokazu and Mitsuishi, Ikuyuki and Mimura, Hidekazu},
    title = {Efficient and precise fabrication of Wolter type-I x-ray mirrors via nickel electroforming replication using quartz glass mandrels},
    journal = {Review of Scientific Instruments},
    volume = {94},
    number = {12},
    pages = {124501},
    year = {2023},
    month = {12},
    issn = {0034-6748},
    doi = {10.1063/5.0160262},
    url = {https://doi.org/10.1063/5.0160262},
    eprint = {https://pubs.aip.org/aip/rsi/article-pdf/doi/10.1063/5.0160262/18260147/124501_1_5.0160262.pdf},
}

@inproceedings{Ampuku2024_SPIE,
	author    = "K. Ampuku and K. Sakuta and R. Fujii and Y. Yoshida and K. Okada and K. Yoshihira and T. Kano and N. Ishida and W. Kato and Y. Inoue and K. Tamura and K. Miyata and N. Narukage and Gota Yamaguchi and S. Ito and S. Mohri and T. Kume and Y. Matsuzawa and Y. Imamura and T. Saito and K. Hiraguri and H. Hashizume and H. Mimura and I. Mitsuishi",
	title     = "Development of x-ray optics for the solar flare sounding rocket {FOXSI-4}: ground calibration",
	booktitle = "Proc. SPIE",
	volume    = "13093",
	pages     = "1309323",
	year      = "2024",
	doi       = "10.1117/12.3018109"
}

@inproceedings{Yoshida2024_SPIE,
	author    = "Y. Yoshida and K. Sakuta and K. Ampuku and R. Fujii and K. Okada and K. Yoshihira and T. Kano and N. Ishida and W. Kato and Y. Inoue and K. Tamura and K. Miyata and N. Narukage and Gota Yamaguchi and S. Ito and S. Mohri and T. Kume and Y. Matsuzawa Im and Y. Imamura and T. Saito and K. Hiraguri and H. Hashizume and H. Mimura and I. Mitsuishi",
	title     = "Development of x-ray optics for the solar flare sounding rocket {FOXSI-4}: ray-tracing simulation",
	booktitle = "Proc. SPIE",
	volume    = "13093",
	pages     = "130931G",
	year      = "2024",
	doi       = "10.1117/12.3018175"
}

@article{CXRO,
  author  = {B. L. Henke and E. M. Gullikson and J. C. Davis},
  title   = {X-ray interactions: photoabsorption, scattering, transmission, and reflection at {$E = 50$--$30000\text{ eV}$}, {$Z = 1$--$92$}},
  journal = {Atomic Data and Nuclear Data Tables},
  volume  = {54},
  number  = {2},
  pages   = {181--342},
  year    = {1993},
  doi     = {10.1006/adnd.1993.1013}
}

@inproceedings{Hagino2025_SPIE,
author = {Kouichi Hagino and Tatsuaki Kato and Toshiya Iwata and Masahiro Ichihashi and Hiroumi Matsuhashi and Gen Fujimoto and Riki Sato and Hirokazu Odaka and Noriyuki Narukage and Shota Arai and Takahiro Minami and Satoshi Takashima and Aya Bamba},
title = {{Development of solar flare x-ray polarimeter with micro-pixel CMOS sensors}},
volume = {13625},
booktitle = {UV, X-Ray, and Gamma-Ray Space Instrumentation for Astronomy XXIV},
editor = {Oswald H. Siegmund and Keri Hoadley},
organization = {International Society for Optics and Photonics},
publisher = {SPIE},
pages = {1362515},
year = {2025},
doi = {10.1117/12.3062390},
URL = {https://doi.org/10.1117/12.3062390}
}

@article{Kaaret2019_apj,
doi = {10.3847/1538-4357/ab4193},
url = {https://doi.org/10.3847/1538-4357/ab4193},
year = {2019},
month = {oct},
publisher = {The American Astronomical Society},
volume = {884},
number = {2},
pages = {162},
author = {Kaaret, P. and Zajczyk, A. and LaRocca, D. M. and Ringuette, R. and Bluem, J. and Fuelberth, W. and Gulick, H. and Jahoda, K. and Johnson, T. E. and Kirchner, D. L. and Koutroumpa, D. and Kuntz, K. D. and McCurdy, R. and Miles, D. M. and Robison, W. T. and Silich, E. M.},
title = {HaloSat: A CubeSat to Study the Hot Galactic Halo},
journal = {The Astrophysical Journal}
}

@ARTICLE{Ampuku2026_apj,
       author = {{Ampuku}, Kazuki and {Mitsuishi}, Ikuyuki and {Kaaret}, Philip and {Matsushita}, Kyoko and {Fukushima}, Kotaro and {Angelini}, Lorella and {Koutroumpa}, Dimitra and {Kuntz}, K.~D.},
        title = "{Probing the All-sky Distribution of Soft X-Ray Emission Associated with the Milky Way}",
      journal = {The Astrophysical Journal},
         year = 2026,
        month = nov,
       volume = {1011},
       number = {1},
          eid = {55},
        pages = {55},
          doi = {10.3847/1538-4357/aea6ce},
archivePrefix = {arXiv},
       eprint = {2609.16688},
 primaryClass = {astro-ph.GA},
       adsurl = {https://scixplorer.org/abs/2026ApJ..1011...55A}
}

@ARTICLE{Tamagawa2025_pasj,
       author = {{Tamagawa}, Toru and {Enoto}, Teruaki and {Kitaguchi}, Takao and {Iwakiri}, Wataru and {Kato}, Yo and {Numazawa}, Masaki and {Mihara}, Tatehiro and {Takeda}, Tomoshi and {Ota}, Naoyuki and {Watanabe}, Sota and et al.},
        title = "{NinjaSat: Astronomical X-ray CubeSat observatory}",
      journal = {Publications of the Astronomical Society of Japan},
         year = 2025,
        month = jun,
       volume = {77},
       number = {3},
        pages = {466-479},
          doi = {10.1093/pasj/psaf014},
archivePrefix = {arXiv},
       eprint = {2412.03016},
 primaryClass = {astro-ph.IM},
       adsurl = {https://scixplorer.org/abs/2025PASJ...77..466T}
}

@ARTICLE{Takeda2025_pasj,
       author = {{Takeda}, Tomoshi and {Tamagawa}, Toru and {Enoto}, Teruaki and {Kitaguchi}, Takao and {Kato}, Yo and {Mihara}, Tatehiro and {Iwakiri}, Wataru and {Numazawa}, Masaki and {Ota}, Naoyuki and {Watanabe}, Sota and et al.},
        title = "{NinjaSat monitoring of Type I X-ray bursts from the clocked burster SRGA J144459.2-604207}",
      journal = {Publications of the Astronomical Society of Japan},
         year = 2025,
        month = jun,
       volume = {77},
       number = {3},
        pages = {L24-L30},
          doi = {10.1093/pasj/psaf003},
archivePrefix = {arXiv},
       eprint = {2411.10992},
 primaryClass = {astro-ph.HE},
       adsurl = {https://scixplorer.org/abs/2025PASJ...77L..24T}
}

@inproceedings{Ezoe2022_spieproc,
author = {Yuichiro Ezoe and Ryu Funase and Harunori Nagata and Yoshizumi Miyoshi and Hiroshi Nakajima and Ikuyuki Mitsuishi and Kumi Ishikawa and Yosuke Kawabata and Shintaro Nakajima and Landon Kamps and Masaki Numazawa and Tomokage Yoneyama and Kouichi Hagino and Yosuke Matsumoto and Keisuke Hosokawa and Satoshi Kasahara and Junko Hiraga and Kazuhisa Mitsuda and Masaki Fujimoto and Munetaka Ueno and Atsushi Yamazaki and Hiroshi Hasegawa and Takefumi Mitani and Yasuhiro Kawakatsu and Takahiro Iwata and Hiroyuki Koizumi and Hironori Sahara and Yoshiaki Kanamori and Kohei Morishita},
title = {{GEO-X (GEOspace X-ray imager) }},
volume = {12181},
booktitle = {Space Telescopes and Instrumentation 2022: Ultraviolet to Gamma Ray},
editor = {Jan-Willem A. den Herder and Shouleh Nikzad and Kazuhiro Nakazawa},
organization = {International Society for Optics and Photonics},
publisher = {SPIE},
pages = {1218124},
year = {2022},
doi = {10.1117/12.2629107},
URL = {https://doi.org/10.1117/12.2629107}
}

@INPROCEEDINGS{Yuan2018_spieproc,
       author = {{Yuan}, Weimin and {Zhang}, Chen and {Ling}, Zhixing and {Zhao}, Donghua and {Wang}, Wenxin and {Chen}, Yong and {Lu}, Fangjun and {Zhang}, Shuang-Nan and {Cui}, Wei},
        title = "{Einstein Probe: a lobster-eye telescope for monitoring the x-ray sky}",
    booktitle = {Space Telescopes and Instrumentation 2018: Ultraviolet to Gamma Ray},
         year = 2018,
       editor = {{den Herder}, Jan-Willem A. and {Nikzad}, Shouleh and {Nakazawa}, Kazuhiro},
       series = {Society of Photo-Optical Instrumentation Engineers (SPIE) Conference Series},
       volume = {10699},
        month = jul,
          eid = {1069925},
        pages = {1069925},
          doi = {10.1117/12.2313358},
       adsurl = {https://scixplorer.org/abs/2018SPIE10699E..25Y}
}

@article{Fujii2026_pasp,
doi = {10.1088/1538-3873/ae3b74},
url = {https://doi.org/10.1088/1538-3873/ae3b74},
year = {2026},
month = {apr},
publisher = {The Astronomical Society of the Pacific},
volume = {138},
number = {4},
pages = {045003},
author = {Fujii, Ryuto and Sakuta, Koki and Ampuku, Kazuki and Yoshida, Yusuke and Yoshihara, Makoto and Takigawa, Ayumu and Yoshihira, Keitoku and Kano, Tetsuo and Ishida, Naoki and Narukage, Noriyuki and Tamura, Keisuke and Miyata, Kikuko and Yamaguchi, Gota and Takano, Hidekazu and Kohmura, Yoshiki and Mohri, Shutaro and Kume, Takehiro and Matsuzawa, Yusuke and Imamura, Yoichi and Saito, Takahiro and Hiraguri, Kentaro and Hashizume, Hirokazu and Mimura, Hidekazu and Mitsuishi, Ikuyuki},
title = {Development of Electroformed X-Ray Optics Bridging Synchrotron Radiation Technology and Space Astronomy},
journal = {Publications of the Astronomical Society of the Pacific}
}

@inproceedings{Ishida2026_spieproc,
author = {Yamato Ishida and Yusuke Yoshida and Makoto Yoshihara and Koki Sakuta and Kazuki Ampuku and Keitoku Yoshihira and Tetsuo Kano and Naoki Ishida and Yoichi Yatsu and Yoshizumi Miyoshi and Kazushi Asamura and Noriko Yamasaki and Toru Tamagawa and Noriyuki Narukage and Yoshitaka Inoue and Takashi Okajima and Keisuke Tamura and Kikuko Miyata and Gota Yamaguchi and Shutaro Mohri and Takehiro Kume and Yusuke Matsuzawa and Yoichi Imamura and Takahiro Saito and Kentaro Hiraguri and Hirokazu Hashizume and Hidekazu Mimura and Ikuyuki Mitsuishi},
title = {{Compact, high-sensitivity x-ray imaging spectroscopic instruments for CubeSats: simulations}},
volume = {14146},
booktitle = {Space Telescopes and Instrumentation 2026: Ultraviolet to Gamma Ray},
editor = {Shouleh Nikzad and Kazuhiro Nakazawa and Marco Feroci},
organization = {International Society for Optics and Photonics},
publisher = {SPIE},
pages = {1414653},
year = {2026},
doi = {10.1117/12.3105668},
URL = {https://doi.org/10.1117/12.3105668}
}

@INPROCEEDINGS{Mitsuishi2026_spieproc,
       author = {{Mitsuishi}, Ikuyuki and {Yoshida}, Yusuke and {Yoshihara}, Makoto and {Ishida}, Yamato and {Ampuku}, Kazuki and {Tanaka}, Ryoma and {Yoshihira}, Keitoku and {Kano}, Tetsuo and {Ishida}, Naoki and {Ando}, Kana and et al.},
        title = "{Compact, high-sensitivity imaging spectroscopic instruments for CubeSats: development status, simulations, and future prospects}",
    booktitle = {Society of Photo-Optical Instrumentation Engineers (SPIE) Conference Series},
         year = 2026,
       series = {Society of Photo-Optical Instrumentation Engineers (SPIE) Conference Series},
       volume = {14146},
        month = aug,
    publisher = {SPIE},
          eid = {141461H},
        pages = {141461H},
          doi = {10.1117/12.3105343},
       adsurl = {https://scixplorer.org/abs/2026SPIE14146E..1HM}
}

@article{Jansen2001_aa,
  author  = {Jansen, F. and Lumb, D. and Altieri, B. and
             Clavel, J. and Ehle, M. and Erd, C. and
             Gabriel, C. and Guainazzi, M. and
             Gondoin, P. and Much, R. and Munoz, R. and
             Santos, M. and Schartel, N. and Texier, D. and
             Vacanti, G.},
  title   = {{XMM-Newton} observatory.
             I. The spacecraft and operations},
  journal = {Astronomy and Astrophysics},
  year    = {2001},
  volume  = {365},
  pages   = {L1--L6},
  doi     = {10.1051/0004-6361:20000036},
  adsurl  = {https://ui.adsabs.harvard.edu/abs/2001A%26A...365L...1J}
}

@article{Tashiro2025_pasj,
  author  = {Tashiro, M. and Kelley, R. and
             Watanabe, S. and Maejima, H. and others},
  title   = {{X-Ray Imaging and Spectroscopy Mission}},
  journal = {Publications of the Astronomical Society
             of Japan},
  year    = {2025},
  volume  = {77},
  number  = {Supplement 1},
  pages   = {S1--S9},
  doi     = {10.1093/pasj/psaf023}
}

@article{Kashyap2020_ao,
author = {Vinay L. Kashyap and Jaesub Hong and Suzanne Romaine and Leandra Sethares and Vincenzo Cotroneo and Daniele Spiga and Larry Nittler},
journal = {Appl. Opt.},
number = {18},
pages = {5560--5569},
publisher = {Optica Publishing Group},
title = {Designing miniature x-ray optics for the SmallSat lunar science mission concept CubeX},
volume = {59},
month = {Jun},
year = {2020},
url = {https://opg.optica.org/ao/abstract.cfm?URI=ao-59-18-5560},
doi = {10.1364/AO.393554},
}
\bibliographystyle{spiejour}   



\vspace{2ex}\noindent\textbf{Yamato Ishida} is a master's student at Nagoya University's Uxg Lab. He earned his bachelor's degree from Nagoya University in 2026. His research interests include X-ray telescope development. He is a member of SPIE, the Astronomical Society of Japan, and the Optical Society of Japan (OSJ). He works on the optical design and experimental evaluation of nested Wolter-I X-ray mirrors for CubeSats and small satellites. He also leads ray-tracing simulations and feasibility studies targeting black holes and stars.

\vspace{2ex}\noindent\textbf{Ikuyuki Mitsuishi} received his PhD in physics from the University of Tokyo in 2012. He is currently a lecturer at the Graduate School of Science, Nagoya University. He led the development of thin-film filters for the FOXSI-3 sounding rocket experiment and thermal shields for the Imaging X-ray Polarimetry Explorer (IXPE), as well as the Japanese-provided soft and hard X-ray optics for the FOXSI-4 and FOXSI-5 sounding rocket missions. He is currently the principal investigator of COMIX (Compact Modular Imager for X-rays), a project developing ultra-short-focal-length X-ray optics and ultrathin graphene-based filters for small space platforms, including CubeSats and microsatellites. His observational research interests span high-energy astrophysical phenomena across a wide range of spatial scales, from stars and the Milky Way to starburst galaxies, galaxy clusters, and large-scale structures in the Universe.

\vspace{1ex}
\noindent Biographies and photographs of the other authors are not available.

\listoffigures
\listoftables

\end{spacing}
\end{document}